\documentclass[journal]{IEEEtran}
\IEEEoverridecommandlockouts
\usepackage{cite}
\usepackage{amsmath,amssymb,amsfonts,upgreek}
\usepackage{algorithmic}
\usepackage{textcomp}
\usepackage{xcolor}
\usepackage{cite}
\usepackage{url}
\usepackage{microtype}
\usepackage{amsfonts}
\usepackage{amssymb}
\usepackage{mathrsfs}
\usepackage{euscript}
\usepackage{graphicx}
\usepackage{multirow}
\usepackage{algorithm}
\usepackage{algorithmic}
\usepackage{changepage}
\usepackage{color}
\usepackage{silence}
\usepackage{caption}
\usepackage{subcaption}
\usepackage{todonotes}
\usepackage{scalerel}
\usepackage{tikz}
\usepackage{pgfplots} \usepgfplotslibrary{groupplots} \pgfplotsset{compat=1.18}
\usetikzlibrary{svg.path}
\usepackage{balance}
\usepackage{svg}
\usetikzlibrary{fit, positioning, shapes.geometric, fit, arrows.meta, calc, backgrounds}
\usepackage{pgfplots}
\pgfplotsset{compat=newest}
\definecolor{darkgreen}{rgb}{0, 0.5, 0} %
\definecolor{lightpurple}{rgb}{0.7, 0.4, 1} %
\definecolor{orcidlogocol}{HTML}{A6CE39}
\tikzset{
orcidlogo/.pic={
\fill[orcidlogocol] svg{M256,128c0,70.7-57.3,128-128,128C57.3,256,0,198.7,0,128C0,57.3,57.3,0,128,0C198.7,0,256,57.3,256,128z};
\fill[white] svg{M86.3,186.2H70.9V79.1h15.4v48.4V186.2z}
svg{M108.9,79.1h41.6c39.6,0,57,28.3,57,53.6c0,27.5-21.5,53.6-56.8,53.6h-41.8V79.1z M124.3,172.4h24.5c34.9,0,42.9-26.5,42.9-39.7c0-21.5-13.7-39.7-43.7-39.7h-23.7V172.4z}
svg{M88.7,56.8c0,5.5-4.5,10.1-10.1,10.1c-5.6,0-10.1-4.6-10.1-10.1c0-5.6,4.5-10.1,10.1-10.1C84.2,46.7,88.7,51.3,88.7,56.8z};
}
}
\newcommand\orcidicon[1]{\href{https://orcid.org/#1}{\mbox{\scalerel*{
\begin{tikzpicture}[yscale=-1,transform shape]
\pic{orcidlogo};
\end{tikzpicture}
}{|}}}}
\usepackage[colorlinks=true,linkcolor=blue,citecolor=blue]{hyperref}

\newtheorem{proposition}{Proposition}
\newtheorem{lemma}{\bf{Lemma}}

\def\BibTeX{{\rm B\kern-.05em{\sc i\kern-.025em b}\kern-.08em
T\kern-.1667em\lower.7ex\hbox{E}\kern-.125emX}}
\usepackage[most]{tcolorbox}

\usepackage{booktabs}

\newcommand{\RR}{\mathbb{R}}
\newcommand{\HH}{\mathrm{H}}
\newcommand{\tr}{\operatorname{tr}}
\newcommand{\diag}{\operatorname{diag}}
\newcommand{\CN}{\mathcal{CN}}
\newcommand{\Kset}{\mathcal{K}}

\usepackage{xcolor}

\usepackage{eso-pic}
\AddToShipoutPictureFG*{\AtPageLowerLeft{\put(\LenToUnit{\dimexpr0.5\paperwidth-0.5\textwidth\relax},\LenToUnit{0.3in}){%
\parbox{\textwidth}{\centering\footnotesize This work has been submitted to the IEEE for possible publication.\\
Copyright may be transferred without notice, after which this version may no longer be accessible.}}}}
\begin{document}

\author{
$\text{Jalal Jalali}^{\orcidicon{0000-0002-3609-6775}}$,\ \IEEEmembership{Member, IEEE},
$\text{Mostafa Darabi}^{\orcidicon{0000-0003-4194-3307}}$,\ \IEEEmembership{Member, IEEE},
\text{and}\
$\text{Natasha Devroye
}^{\orcidicon{0000-0002-1619-4095}}$,\ \IEEEmembership{Fellow, IEEE} 
\vspace{-2.0em}
\thanks{Jalal Jalali, the corresponding author (\href{mailto:josh@juliaspace.com}{\texttt{josh@juliaspace.com}}), and Mostafa Darabi are with the Wireless Communication Research Group, JuliaSpace LLC, Chicago, IL, USA. Natasha Devroye is with the Department of Electrical and Computer Engineering, University of Illinois Chicago (UIC), Chicago, IL, USA. All the authors contribute equally to this paper. An interactive simulator, all simulation results, and the code to reproduce them are available at \href{https://lumensat.github.io}{\texttt{https://lumensat.github.io}}.}
}

\title{\huge LUMEN: Learned Uncertainty-Aware Manifold Estimation for Satellite Positioning in Massive MIMO Multi-LEO Networks}

\maketitle

\bstctlcite{IEEEexample:BSTcontrol} %

\begin{abstract}
Low-Earth-orbit (LEO) satellites equipped with massive multiple-input multiple-output (MIMO) arrays can locate users from downlink angles of departure (AODs) without clock synchronization. At low signal-to-noise ratios (SNRs), however, unreliable AOD estimates can severely degrade positioning accuracy. We propose LUMEN, a learning-based framework that estimates both the AODs and their reliability using a lightweight neural network trained on single-satellite data. A Gauss--Newton method then combines these estimates on the Earth's surface to determine the user position and its confidence ellipse. Simulations of the full receive chain show that LUMEN stays within 4\% of the position error bound down to $-30$~dB and extends the operating range by 14~dB over subspace estimation. LUMEN matches the accuracy of likelihood grid search while providing reliable uncertainty estimates that flag inaccurate positions. It generalizes to new satellite constellations without retraining.
\end{abstract}


\section{Introduction}\label{section_1}

\IEEEPARstart{L}{ow}-Earth-orbit (LEO) mega-constellations offer strong signals, rapid geometry changes, and global coverage for satellite-navigation backup~\cite{reid2018broadband} and positioning in 3GPP non-terrestrial networks (NTNs)~\cite{3gpp38811}.
Massive multiple-input multiple-output (MIMO) arrays~\cite{xiang2024massive} provide angular resolution for integrated communication and localization~\cite{you2024integrated,zhu2025robust}.
Because satellite and user-terminal (UT) clocks are not synchronized, time-based positioning~\cite{emenonye2025fundamentals} suffers from clock biases.
Angles avoid these timing biases: downlink angles of departure (AODs), combined with known UT altitude, determine position. The two-step method in~\cite{li2026massive} estimates AODs by beamspace tensor-ESPRIT~\cite{zoltowski1996closed} and fuses the rays on Earth's surface using Riemannian conjugate gradients (RCG) with SNR-based weights.

\begin{figure*}[t]
\vspace{-0mm}
\centering
\resizebox{\textwidth}{!}{\begin{tikzpicture}[
  font=\scriptsize, >={Stealth[length=1.5mm]},
  blk/.style={draw, rounded corners=2pt, align=center, inner sep=2.5pt, minimum height=9mm, line width=0.5pt},
  nn/.style={blk, fill=lightpurple!20, draw=lightpurple!80!black},
  geo/.style={blk, fill=darkgreen!10, draw=darkgreen!75!black},
  phy/.style={blk, fill=blue!6, draw=blue!55!black},
  flow/.style={->, line width=0.6pt, draw=black!75},
  lobe/.style={fill=orange!85},
]
\fill[blue!7] (0,0.12) arc[start angle=101.2, end angle=78.8, radius=19.1cm] -- (7.45,-0.80) -- (0,-0.80) -- cycle;
\draw[line width=0.9pt, darkgreen!70!black] (0,0.12) arc[start angle=101.2, end angle=78.8, radius=19.1cm];
\node[anchor=south west, text=darkgreen!50!black, inner sep=1pt] at (0.08,-0.78) {Earth{\color{black}'s surface} $\mathcal{S}=\{\mathbf{p}\in\mathbb{R}^3:\|\mathbf{p}\|=R_\mathrm{e}\}$};
\draw[densely dotted, black!40] (0.25,4.33) arc[start angle=99.5, end angle=80.5, radius=21.5cm];
\draw[<->, black!55, line width=0.4pt] (0.12,0.17) -- node[left, inner sep=1pt] {$H$} (0.12,4.30);
\node[align=center, black!70] at (3.75,5.62) {known $\mathbf{q}_m$ and {\color{black} orientation} $\mathbf{R}_m$; $24{\times}24$ UPA with $16{\times}16$ DFT beams};

\coordinate (UT) at (4.15,0.50);
\coordinate (S1) at (0.95,4.66);
\coordinate (S2) at (3.55,4.93);
\coordinate (SM) at (6.45,4.72);

\begin{scope}[on background layer]
  \foreach \px/\py/\ang in {0.95/4.57/-51.8, 3.55/4.84/-82.1, 6.45/4.63/-119.1}{
    \foreach \d/\op in {-16/0.10,-8/0.16,0/0.30,8/0.16,16/0.10}{
      \fill[lobe, opacity=\op, rotate around={\ang+\d:(\px,\py)}] ($(\px,\py)+(0.78,0)$) ellipse [x radius=0.78, y radius=0.11];
    }
  }
\end{scope}
\foreach \px/\py in {0.95/4.57, 3.55/4.84, 6.45/4.63} \draw[red!75!black, densely dashed, line width=0.6pt] (\px,\py) -- (UT);
\path (0.95,4.57) -- (UT) node[pos=0.56, sloped, above, red!70!black, inner sep=1.5pt] {AOD $(u_1,v_1)$};
\path (6.45,4.63) -- (UT) node[pos=0.50, sloped, above, red!70!black, inner sep=1.5pt] {AOD $(u_M,v_M)$};
\node[black!70] at (5.0,4.97) {$\cdots$};

\foreach \S/\m in {S1/1,S2/2,SM/M}{
  \begin{scope}[shift={(\S)}]
    \fill[black!72] (-0.17,0.0) rectangle (0.17,0.26);
    \foreach \s in {-1,1}{
      \draw[fill=blue!40, draw=blue!70!black, line width=0.3pt] (\s*0.21,0.05) rectangle (\s*0.6,0.21);
      \foreach \k in {0.31,0.41,0.51} \draw[blue!80!black, line width=0.2pt] (\s*\k,0.05) -- (\s*\k,0.21);
    }
    \draw[fill=orange!25, draw=orange!70!black, line width=0.3pt] (-0.13,-0.09) rectangle (0.13,0.0);
    \foreach \k in {-0.065,0,0.065} \draw[orange!70!black, line width=0.15pt] (\k,-0.09) -- (\k,0.0);
    \node[anchor=south, inner sep=1.5pt] at (0,0.26) {SAT $\m$};
  \end{scope}
}

\draw[darkgreen!60!black, line width=0.45pt, fill=darkgreen!12, fill opacity=0.9] ($(UT)+(-0.78,-0.03)$) -- ($(UT)+(0.72,0.03)$) -- ($(UT)+(0.95,0.27)$) -- ($(UT)+(-0.55,0.21)$) -- cycle;
\fill[darkgreen!60, opacity=0.6] ($(UT)+(0.09,0.12)$) ellipse [x radius=0.36, y radius=0.065];
\node[darkgreen!40!black, anchor=west] at ($(UT)+(0.92,0.20)$) {$\mathrm{T}_{\mathbf{p}}\mathcal{S}$: $\hat{\mathbf{p}}$, $\widehat{\boldsymbol{\Sigma}}_{\mathbf{p}}$};
\fill[black!75] ($(UT)+(-0.08,0.03)$) rectangle ($(UT)+(0.08,0.17)$);
\draw[fill=orange!25, draw=orange!70!black, line width=0.3pt] ($(UT)+(-0.08,0.17)$) rectangle ($(UT)+(0.08,0.23)$);
\node[anchor=north, align=center, inner sep=1.5pt] at ($(UT)+(0.25,-0.04)$) {UT at unknown $\mathbf{p}\in\mathcal{S}$\\($8{\times}8$ UPA, unknown orientation)};

\begin{scope}[shift={(0.55,1.30)}]
  \draw[line width=0.5pt, fill=white] (0,0) circle (0.16);
  \draw[line width=0.6pt] (0,0) -- (0,0.115); \draw[line width=0.6pt] (0,0) -- (0.085,-0.03);
  \node[anchor=west, align=left, inner sep=1.5pt] at (0.18,0) {clocks not synchronised\\$\Rightarrow$ delays $\tau_m$ are nuisance};
\end{scope}

\begin{scope}[xshift=7.95cm]
  \node[phy] (pil) at (1.08,4.40) {beam-domain\\pilots $\widehat{\mathbf{H}}^m_n$\\$n=1,\dots,N_\mathrm{sc}$};
  \node[phy, right=0.36cm of pil] (fe) {clock-agnostic front-end\\{\color{black} delay search} + rank one\\$\Rightarrow\mathbf{y}^m_{\mathrm{x}},\mathbf{y}^m_{\mathrm{y}}\in\mathbb{C}^{16}$};
  \node[nn, right=0.36cm of fe] (nbe) {\textbf{NBE} (shared $\boldsymbol{\Theta}$)\\1-D CNN localizer\\$\rightarrow$ $L$ unfolded Newton\\$\rightarrow$ uncertainty head};
  \draw[flow] (pil) -- (fe);
  \draw[flow] (fe) -- (nbe);
  \begin{scope}[on background layer]
    \node[fit=(pil)(fe)(nbe), draw=black!30, fill=black!4, rounded corners=3pt, inner sep=3pt, xshift=2.5pt, yshift=-2.5pt] {};
    \node[fit=(pil)(fe)(nbe), draw=black!45, fill=white, rounded corners=3pt, inner sep=3pt] (stack) {};
  \end{scope}
  \node[anchor=south west, black!60, inner sep=1.5pt] at (stack.north west) {per satellite $m=1,\dots,M$ (same weights $\boldsymbol{\Theta}$ for all)};

  \begin{scope}[shift={(1.0,2.45)}]
    \foreach \i/\h in {0/0.04,1/0.06,2/0.05,3/0.10,4/0.30,5/0.62,6/0.52,7/0.18,8/0.06,9/0.07,10/0.04}
      \fill[blue!45] (\i*0.13,0) rectangle ++(0.09,\h);
    \draw[black!50, line width=0.3pt] (-0.04,0) -- (1.45,0);
    \draw[red!70!black, line width=0.6pt] (0.762,0) -- (0.762,0.70);
    \node[red!70!black, anchor=south, inner sep=1pt] at (0.762,0.70) {$\hat u_m$};
    \node[anchor=west, align=left, black!70, inner sep=1pt] at (1.5,0.33) {$|\mathbf{y}^m_{\mathrm{x}}|$ over $16$ DFT beams:\\sub-beam AOD estimate};
  \end{scope}

  \node[align=center, inner sep=1pt] (out) at (nbe.south |- 0,2.80) {$(\hat u_m,\hat v_m)$ and learned precision\\$\boldsymbol{\Lambda}_m=\mathrm{diag}(\hat\sigma^{-2}_{u,m},\hat\sigma^{-2}_{v,m})$};
  \draw[flow] (stack.south -| nbe.south) -- (out.north);

  \node[geo] (fus) at (6.80,1.25) {\textbf{Uncertainty-weighted fusion {\color{black} on $\mathcal{S}$}}\\ray--sphere init.\ $\rightarrow$ Riemannian Gauss--Newton\\on $\mathrm{T}_{\mathbf{p}}\mathcal{S}$ (exp.\ map) $\rightarrow$ Student-$t$ reweighting};
  \draw[flow] (out.south) -- (out.south |- fus.north);
  \node[geo, fill=darkgreen!22] (pout) at (2.05,1.25) {$\hat{\mathbf{p}}\in\mathcal{S}$, $\widehat{\boldsymbol{\Sigma}}_{\mathbf{p}}$\\position and calibrated\\95\% confidence ellipse};
  \draw[flow] (fus) -- (pout);
  \node[blk, dashed, draw=lightpurple!75!black, fill=lightpurple!6, text=lightpurple!40!black, minimum height=6mm, anchor=east]
     (train) at (nbe.east |- 0,0.05) {\textbf{offline training, once}: Gaussian NLL on simulated \emph{single-satellite} data\\no constellation is learned $\Rightarrow$ any $M$ and geometry without retraining};
  \coordinate (tr2) at ($(nbe.east |- train.east)+(0.30,0)$);
  \coordinate (tr3) at ($(nbe.east)+(0.30,0)$);
  \draw[->, densely dashed, lightpurple!75!black, line width=0.6pt] (train.east) -- (tr2) -- (tr3) -- (nbe.east);
\end{scope}
\end{tikzpicture}}
\caption{System model and LUMEN. $M$ massive MIMO LEO satellites with known positions $\mathbf{q}_m$ and orientations $\mathbf{R}_m$ serve a UT on the Earth's surface $\mathcal{S}$ through DFT beams. A shared neural beamspace estimator (NBE) produces AOD estimates and variances, and uncertainty-weighted Riemannian Gauss--Newton fusion on $\mathcal{S}$ returns the position $\hat{\mathbf{p}}$ and a local uncertainty ellipse $\widehat{\boldsymbol{\Sigma}}_{\mathbf{p}}$.}
\vspace{-0mm}
\label{fig:system}
\end{figure*}
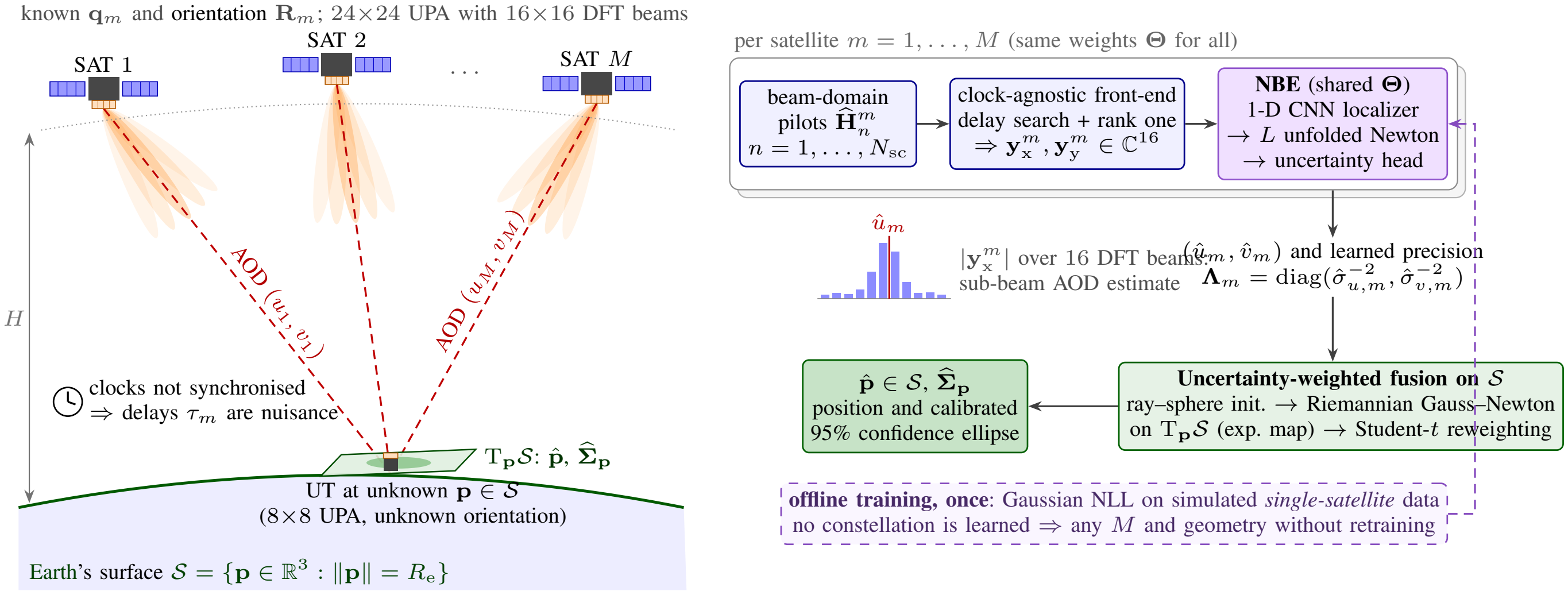

\looseness=-1 Existing AOD-based methods leave three gaps. First, subspace estimators lose accuracy at low SNR, whereas the maximum-likelihood (ML) estimate stays near the Cramér--Rao bound (CRB) until it confuses beam lobes. 
Second, SNR-based weights cannot identify erroneous angle estimates caused by sidelobe selection or delay-search errors.
Third, no confidence region is given, although safety-critical positioning needs one for integrity monitoring~\cite{zhu2018gnss}. Deep learning (DL) can learn estimators from data~\cite{vieira2017deep,papageorgiou2021deep,shmuel2024subspacenet}, but position regressors must be retrained whenever the satellites move, and learned angle estimators target accuracy rather than variances that can weight a fusion~\cite{jalali2026feeding}.

\looseness=-1 LUMEN (\emph{learned uncertainty-aware manifold estimation}) addresses these gaps (Fig.~\ref{fig:system})by combining model-based DL~\cite{shlezinger2023model}, algorithm unrolling~\cite{monga2021algorithm}, and Gaussian negative log-likelihood (NLL) training for uncertainty estimation~\cite{kendall2017uncertainties}.
Our main contributions are as follows. First, we formulate the positioning problem (\S\ref{section_2}) and show that the AOD Fisher information of each satellite decomposes into two identical 1D problems (Lemma~\ref{lem:decouple}). This allows the same estimator to serve all satellites and array axes. Second, we develop a neural beamspace estimator (NBE) that learns to estimate each AOD and its variance from single-satellite data. It achieves ML accuracy while accounting for uncertainty arising from beam ambiguity. Third, we develop a Riemannian Gauss--Newton method that combines AOD uncertainties and residual-based weights to estimate the UT position on the Earth's surface and its $95\%$ confidence ellipse (Algorithm~\ref{alg:lumen}). Fourth, we evaluate the entire receive chain and isolate the contributions of AOD estimation, uncertainty weighting, and residual weighting.

\section{System Model and Problem Formulation}\label{section_2}
\subsection{Geometry and Signal Model}
Consider $M$ LEO satellites at known positions $\mathbf{q}_m\in\RR^3$, $m\in\{1,\dots,M\}$, with known orientations $\mathbf{R}_m=[\mathbf{r}_{m,1},\mathbf{r}_{m,2},\mathbf{r}_{m,3}]$. The columns of $\mathbf{R}_m$ represent the two axes and the normal of a uniform planar array (UPA) with $N_\mathrm{x}\times N_\mathrm{y}$ elements.
The UT lies on the Earth's surface $\mathcal{S}=\{\mathbf{p}\in\RR^3:\|\mathbf{p}\|=R_\mathrm{e}\}$, i.e., the altitude of the UT is known. Its AOD from satellite $m$ is described by the direction cosines:
\begin{equation}
\mathbf{h}_m(\mathbf{p})\triangleq\begin{bmatrix}u_m\\ v_m\end{bmatrix}=\frac{1}{r_m}[\mathbf{r}_{m,1},\mathbf{r}_{m,2}]^{\mathrm{T}}(\mathbf{p}-\mathbf{q}_m), \label{eq:aod}
\end{equation}
where $r_m=\|\mathbf{p}-\mathbf{q}_m\|$ is the slant range.
Each satellite applies hybrid beamforming using a discrete Fourier transform (DFT) beam codebook with $R_\mathrm{sa}=K_\mathrm{x}K_\mathrm{y}$ beams. The UT, with unknown orientation, employs an $N_\mathrm{r}$-element UPA with $R_\mathrm{ut}$ receive beams from a DFT codebook, those closest to the satellite direction (e.g., found by a beam sweep).
After Doppler pre-compensation and least-squares pilot removal, the beam-domain channel estimate on subcarrier $n\in\{0,\dots,N_\mathrm{sc}-1\}$ is:
\begin{equation}
\widehat{\mathbf{H}}_n^m=\alpha_m e^{-\jmath 2\pi n f_\mathrm{s}\tau_m}\,\mathbf{b}_{\mathrm{ut},m}\mathbf{b}_{\mathrm{sa},m}^{\mathrm{T}}+\Delta\mathbf{H}_n^m, \label{eq:H}
\end{equation}
where $f_\mathrm{s}$ is the subcarrier spacing, $\alpha_m$ the complex gain, $\tau_m$ the delay, which includes the unknown clock offset, $\mathbf{b}_{\mathrm{ut},m}\in\RR^{R_\mathrm{ut}}$ the UT-side beam response, which depends on the unknown UT orientation, and $\Delta\mathbf{H}_n^m$ the estimation noise with i.i.d.\ $\CN(0,\sigma^2)$ entries. The satellite-side response is $\mathbf{b}_{\mathrm{sa},m}=\mathbf{b}_\mathrm{x}(u_m)\otimes\mathbf{b}_\mathrm{y}(v_m)$, where
\begin{equation}
[\mathbf{b}_\mathrm{x}(u)]_k=D_{N_\mathrm{x}}\big(\pi(u-\nu_k)\big),\quad D_N(a)=\frac{\sin(Na/2)}{N\sin(a/2)}, \label{eq:beam}
\end{equation}
$\nu_k=-1+2k/N_\mathrm{x}$, $k\in\Kset_\mathrm{x}$, are the centers of $K_\mathrm{x}$ contiguous DFT beams, and $\mathbf{b}_\mathrm{y}(v)$ is defined likewise.
With the phase reference at the array centers, all beam responses are real-valued.
We define the SNR as $\bar\gamma=|\alpha|^2/(R_\mathrm{ut}R_\mathrm{sa}\sigma^2)$ for a user directly below a satellite, at the orbit altitude $H$, where $|\alpha_m|^2\propto (H/r_m)^2$.

\subsection{Problem Formulation and Assumptions}\label{sec:problem}
We observe the channel estimates $\widehat{\mathbf{H}}_n^m$ in~\eqref{eq:H} across all subcarriers and satellites. The known parameters are $\mathbf{q}_m$, $\mathbf{R}_m$, the array geometries and codebooks, $N_\mathrm{sc}$, $f_\mathrm{s}$, $R_\mathrm{e}$, and $\sigma^2$. The unknowns are the UT position $\mathbf{p}\in\mathcal{S}$ with two degrees of freedom and the nuisance parameters $\alpha_m$, $\tau_m$, and $\mathbf{b}_{\mathrm{ut},m}$ for each satellite. Our goal is to estimate $\mathbf{p}$ and construct a $95\%$ confidence region.
We assume (A1) a single far-field line-of-sight path per satellite and narrowband array responses, (A2) known satellite orbits and orientations, Doppler pre-compensation, and orthogonal pilots, (A3) a UT on a sphere of known radius with receive beams covering each satellite direction, (A4) white Gaussian noise independent across subcarriers, beams, and satellites, and (A5) fixed geometry during each pilot burst. Lemma~\ref{lem:decouple} and the bound in~\eqref{eq:peb} hold under (A1)--(A5). Proposition~\ref{prop:eff} further requires independent and efficient AOD estimates, as obtained at high SNR. We train the NBE under (A1)--(A4) and evaluate its robustness to array errors in Table~\ref{tab:robust}.

\subsection{Position Error Bound}
The unknowns of satellite $m$ are the AODs $(u_m,v_m)$ and the nuisance parameters: per-link UT-side angles, $\alpha_m$, and $\tau_m$. Let $\mathbf{J}_m\in\RR^{2\times2}$ denote the equivalent Fisher information matrix (EFIM) of $(u_m,v_m)$.
Treating delays and receive directions as unrestricted per-link nuisances, the AOD-only information of $\mathbf{p}$ is
$\mathbf{J}_\mathbf{p}=\sum_m\nabla\mathbf{h}_m^{\mathrm{T}}\mathbf{J}_m\nabla\mathbf{h}_m$ with
$\nabla\mathbf{h}_m=[\mathbf{r}_{m,1},\mathbf{r}_{m,2}]^{\mathrm{T}}(\mathbf{I}-\mathbf{d}_m\mathbf{d}_m^{\mathrm{T}})/r_m$ and $\mathbf{d}_m=(\mathbf{p}-\mathbf{q}_m)/r_m$.
The altitude-constrained position error bound (PEB), a local bound for estimators unbiased in tangent coordinates, is~\cite{marzetta1993simple}:
\begin{equation}
\mathrm{PEB}_\mathrm{con}=\sqrt{\tr\big\{(\mathbf{U}_\mathbf{p}^{\mathrm{T}}\mathbf{J}_\mathbf{p}\mathbf{U}_\mathbf{p})^{-1}\big\}}, \label{eq:peb}
\end{equation}
where the columns of $\mathbf{U}_{\mathbf p}\in\mathbb{R}^{3\times2}$ form an orthonormal basis of the tangent plane $\mathrm{T}_{\mathbf p}\mathcal{S}$.

\section{LUMEN}\label{section_3}

LUMEN splits the positioning problem into one-dimensional AOD estimation tasks and fuses their results on the Earth's surface (Algorithm~\ref{alg:lumen}).

\subsection{Clock-Agnostic Front-End and Decoupling}\label{sec:frontend}
Since $\tau_m$ is unknown, LUMEN treats the delay as a nuisance only. The subcarriers are combined coherently at the delay $\hat\tau_m$ that maximizes the power of the strongest beam pair, $\max_{i,j}|[\sum_n\widehat{\mathbf{H}}_n^m e^{\jmath2\pi nf_\mathrm{s}\tau}]_{ij}|^2$, over the delay window. Two inverse fast Fourier transforms (FFTs) evaluate this power on a grid of half a delay bin, $1/(2N_\mathrm{sc}f_\mathrm{s})$, and a parabola fit refines the peak:
\begin{equation}
\mathbf{G}_m\!=\!\!
\frac{1}{\sqrt{N_\mathrm{sc}\sigma^2}}
\!\!
\sum_{n}\widehat{\mathbf{H}}_n^m e^{\jmath2\pi nf_\mathrm{s}\hat\tau_m}
\!\!\approx \!c_m\mathbf{b}_{\mathrm{ut},m}\mathbf{b}_{\mathrm{sa},m}^{\mathrm{T}}+\mathbf{N}_m, \label{eq:G}
\end{equation}
where $|c_m|^2=\kappa_m=N_\mathrm{sc}R_\mathrm{ut}R_\mathrm{sa}\bar\gamma(H/r_m)^2$. At the true delay, $\mathbf{N}_m$ has i.i.d.\ $\CN(0,1)$ entries. At $\hat\tau_m$ it does not: the search prefers noisy delays, and a failed search leaves mostly noise in $\mathbf{G}_m$. The total power $\|\mathbf{G}_m\|_\mathrm{F}^2$ would add the noise of all $R_\mathrm{ut}R_\mathrm{sa}$ beam pairs and fail much more often at low SNR.
A rank-one reduction then separates the two array axes: with $\hat{\mathbf{w}}_m$ the dominant eigenvector of $\mathbf{G}_m\mathbf{G}_m^{\HH}$, the vector $\mathbf{G}_m^{\mathrm{T}}\hat{\mathbf{w}}_m^*$ is reshaped into a $K_\mathrm{x}\times K_\mathrm{y}$ matrix, where largest singular value $s_1$ and singular vectors $\mathbf{a}_1$, $\mathbf{a}_2$ yield the mode vectors $\mathbf{y}_{\mathrm{x},m}=s_1\mathbf{a}_1$ and $\mathbf{y}_{\mathrm{y},m}=s_1\mathbf{a}_2^*$.
Each mode vector then approximately follows the 1D model:
\begin{equation}
\mathbf{y}=c\,\mathbf{b}(x)+\mathbf{n},\qquad \mathbf{n}\sim\CN(\mathbf{0},\mathbf{I}_K), \label{eq:1d}
\end{equation}
with $x\in\{u_m,v_m\}$, $K\in\{K_\mathrm{x},K_\mathrm{y}\}$, and an unknown complex gain $c$. The next lemma shows that~\eqref{eq:1d} has the same AOD Fisher information as~\eqref{eq:H}.

\begin{lemma}[EFIM decoupling]\label{lem:decouple}
The EFIM of $(u_m,v_m)$ in~\eqref{eq:H} is diagonal, $\mathbf{J}_m=\diag(J_{u,m},J_{v,m})$, with
\begin{equation}
J_{u,m}=2\kappa_m\|\mathbf{b}_{\mathrm{ut},m}\|^2\,\|\mathbf{b}_\mathrm{y}(v_m)\|^2\,\big\|\mathbf{P}^{\perp}_{\mathbf{b}_\mathrm{x}(u_m)}\dot{\mathbf{b}}_\mathrm{x}(u_m)\big\|^2, \label{eq:efim}
\end{equation}
where $\dot{\mathbf{b}}_\mathrm{x}=\partial\mathbf{b}_\mathrm{x}/\partial u$ and $\mathbf{P}^{\perp}_{\mathbf{b}}=\mathbf{I}-\mathbf{b}\mathbf{b}^{\mathrm{T}}/\|\mathbf{b}\|^2$; $J_{v,m}$ follows by exchanging $\mathrm{x}$ and $\mathrm{y}$. Moreover, $J_{u,m}$ equals the equivalent Fisher information of $x=u_m$ in~\eqref{eq:1d} with $|c|^2=\kappa_m\|\mathbf{b}_{\mathrm{ut},m}\|^2\|\mathbf{b}_\mathrm{y}(v_m)\|^2$.
\end{lemma}
\begin{IEEEproof}
The mean of $\mathrm{vec}(\widehat{\mathbf{H}}_n^m)$ is $\alpha_m e^{-\jmath\phi_n}\mathbf{g}_m$, where $\mathbf{g}_m=\mathbf{b}_{\mathrm{sa},m}\otimes\mathbf{b}_{\mathrm{ut},m}$ is real and $\phi_n=2\pi nf_\mathrm{s}\tau_m$. The delay derivative is in quadrature with the angle derivatives, making their Fisher information cross terms zero. Referencing the phase of $\alpha_m$ to the center subcarrier further decouples $\tau_m$ from $\alpha_m$ without changing the EFIM. Taking the Schur complement over $\alpha_m$ yields the angular EFIM $2\kappa_m\dot{\mathbf{G}}^{\mathrm{T}}\mathbf{P}^{\perp}_{\mathbf{g}_m}\dot{\mathbf{G}}$, where $\dot{\mathbf{G}}$ collects the angular derivatives of $\mathbf{g}_m$. The Kronecker structure eliminates cross terms between transmit axes and between transmit and receive angles. Eliminating the UT angles therefore preserves the AOD information, although $\mathbf{J}_m$ depends on the captured receive energy. Its diagonal entries follow from~\eqref{eq:efim}. Applying the same derivation to~\eqref{eq:1d} yields identical entries.
\end{IEEEproof}

\looseness=-1 At high SNR, accurate delay and singular vector estimates allow the mode vectors to retain the AOD information in~\eqref{eq:H}. All $2M$ AOD estimation problems then follow~\eqref{eq:1d}, allowing a single estimator to serve all satellites and array axes.

\subsection{Neural Beamspace Estimator}\label{sec:nbe}

\looseness=-1 The NBE maps mode vector $\mathbf{y}$ to an AOD estimate $\hat{x}$ and its predicted error variance $\hat{\sigma}^2$.
The ML estimate of $x$ under~\eqref{eq:1d} maximizes the concentrated score:
\begin{equation}
F(x)=|\mathbf{b}(x)^{\mathrm{T}}\mathbf{y}|^2/\|\mathbf{b}(x)\|^2, \label{eq:F}
\end{equation}
which may exhibit local maxima at beam sidelobes corresponding to incorrect AOD hypotheses.
At high SNR, the inverse curvature $1/(-F''(\hat x))$ at an interior maximum of~\eqref{eq:F} approximates the variance of $\hat x$.
The NBE $f_{\boldsymbol\Theta}:\mathbf{y}\mapsto(\hat x,\hat\sigma^2)$ embeds this structure in three learned stages (Fig.~\ref{fig:system}).

\looseness=-1 \emph{1) Convolutional localizer:} Dividing by the strongest complex beam measurement reduces gain and phase variations but retains SNR-dependent noise. The four input rows contain the real and imaginary parts of the normalized measurements, the log-scale peak SNR $\hat\gamma=\max_k|y_k|^2$, and the beam index scaled to $[-1,1]$ to encode its grid position.
A 1D convolutional neural network (CNN) with four layers of $48$ channels (kernel sizes $5,5,5,3$, SiLU activations) outputs per-beam logits $\ell_k$ and sub-beam offsets $\delta_k\in(-1,1)$.
The two most likely beams give the hypotheses $x^{(i)}=\nu_{k_i}+\delta_{k_i}\Delta\nu$, $i=1,2$, with $\Delta\nu=2/N$.

\emph{2) Deep-unfolded Newton layers:} Each hypothesis is refined by $L=3$ layers:
\begin{equation}
x\leftarrow\Pi\big[x-\eta_l(\hat\gamma)\,F'(x)/F''(x)\big],\quad l=1,\dots,L, \label{eq:newton}
\end{equation}
where $\eta_l(\hat\gamma)=\mathrm{sigmoid}(a_l\log_{10}\hat\gamma+b_l)$ is a learned, SNR-dependent damping and $\Pi$ limits the step to $\pm\Delta\nu/2$ and $x$ to the beam sector. The refined hypothesis with the larger $F$ is the estimate $\hat x$. If $F''(x)\ge0$, a step of $\Delta\nu/4$ in the direction of $F'(x)$ replaces the Newton step.

\emph{3) Uncertainty head:} The log-variance is predicted as:
\begin{equation}
\log\hat\sigma^2=-\log\big(-F''(\hat x)\big)+g_{\boldsymbol\phi}(\mathbf{z}), \label{eq:unc}
\end{equation}
where $g_{\boldsymbol\phi}$ is a perceptron with two hidden layers of $48$ units and $\mathbf{z}$ contains $\log(-F''(\hat x))$, $\log\hat\gamma$, the log-residual $\log[(\|\mathbf{y}\|^2-F(\hat x))/(K-1)]$, the entropy of $\mathrm{softmax}(\boldsymbol\ell)$, the log-likelihood gap between the two hypotheses, and $\hat x$.
The correction term $g_{\boldsymbol\phi}$ adjusts this variance when the estimate is ambiguous.

\emph{Training:} The NBE is trained on mode vectors obtained from~\eqref{eq:G} at the true delay and the front-end for random angles, UT orientations, ranges, and SNRs by minimizing:
\begin{equation}
\mathcal{L}=\mathbb{E}\Big[\frac{(\hat x-x)^2}{2\hat\sigma^2}+\frac{1}{2}\log\hat\sigma^2\Big]+\lambda\big(\mathcal{L}_\mathrm{CE}+\mathcal{L}_\mathrm{H}\big), \label{eq:loss}
\end{equation}
\looseness=-1 where the NLL targets calibration of $\hat\sigma^2$~\cite{nix1994estimating}, $\mathcal{L}_\mathrm{CE}$ is the cross-entropy between $\boldsymbol\ell$ and the beam nearest to $x$, $\mathcal{L}_\mathrm{H}$ is a Huber loss on the soft-argmax position of the localizer, and $\lambda=0.2$. The localizer is trained through the auxiliary terms only (no gradient flows through its hypotheses), which avoids unstable gradients through the Newton layers. No constellation geometry enters the training.

\subsection{Uncertainty-Weighted Fusion on the Earth's Surface}\label{sec:fusion}
Given the estimates $\hat{\mathbf{y}}_m=[\hat u_m,\hat v_m]^{\mathrm{T}}$ and the learned precisions $\boldsymbol\Lambda_m=\diag(\hat\sigma_{u,m}^{-2},\hat\sigma_{v,m}^{-2})$, a diagonal approximation motivated by $\mathbf{J}_m$ in Lemma~\ref{lem:decouple}, each reweighting round solves the fixed-weight subproblem:
\begin{equation}
\hat{\mathbf{p}}=\arg\min_{\mathbf{p}\in\mathcal{S}}\ \sum_{m=1}^M w_m\,\|\hat{\mathbf{y}}_m-\mathbf{h}_m(\mathbf{p})\|^2_{\boldsymbol\Lambda_m}. \label{eq:fusion}
\end{equation}
At $\mathbf{p}_i$, let $\mathbf{U}_i=\mathbf{U}_{\mathbf{p}_i}$, $\mathbf{A}_m=\nabla\mathbf{h}_m(\mathbf{p}_i)\mathbf{U}_i$, and $\mathbf{e}_m=\hat{\mathbf{y}}_m-\mathbf{h}_m(\mathbf{p}_i)$. A Riemannian Gauss--Newton step solves a $2\times2$ system and moves along a great circle of the sphere:
\begin{align}
\boldsymbol\delta_i&=\Big(\sum_m w_m\mathbf{A}_m^{\mathrm{T}}\boldsymbol\Lambda_m\mathbf{A}_m\Big)^{-1}\sum_m w_m\mathbf{A}_m^{\mathrm{T}}\boldsymbol\Lambda_m\mathbf{e}_m,\nonumber\\
\mathbf{p}_{i+1}&=\cos\!\Big(\frac{\|\boldsymbol\delta_i\|}{R_\mathrm{e}}\Big)\mathbf{p}_i+R_\mathrm{e}\sin\!\Big(\frac{\|\boldsymbol\delta_i\|}{R_\mathrm{e}}\Big)\frac{\mathbf{U}_i\boldsymbol\delta_i}{\|\boldsymbol\delta_i\|}. \label{eq:gn}
\end{align}
\looseness=-1 The iteration starts from the precision-weighted mean of the intersections of the $M$ estimated AOD rays with $\mathcal{S}$, projected onto $\mathcal{S}$. To suppress outlying satellites at low SNR, the weights use a clipped Student-$t$-inspired rule, $w_m=\min\{1,(\nu+2)/(\nu+\|\mathbf{e}_m\|^2_{\boldsymbol\Lambda_m})\}$ with $\nu=4$, after two unweighted steps, updated in three rounds of two steps each. The precisions $\boldsymbol\Lambda_m$ are computed once per satellite, before the fusion, whereas $w_m$ is recomputed from the residuals in each round and scales $\boldsymbol\Lambda_m$ (Algorithm~\ref{alg:lumen}). Finally, LUMEN reports the working tangent-plane covariance $\widehat{\boldsymbol\Sigma}_\mathbf{p}$ and the $95\%$ ellipse in Algorithm~\ref{alg:lumen}.

{\begin{algorithm}[t]
\caption{LUMEN: position and $95\%$ ellipse from the pilots}\label{alg:lumen}
\footnotesize
\begin{algorithmic}[1]
\REQUIRE $\widehat{\mathbf{H}}_n^m$ for all $n$, $m$; $\mathbf{q}_m$, $\mathbf{R}_m$; trained NBE $f_{\boldsymbol\Theta}$
\FOR{$m=1,\dots,M$ (in parallel)}
\STATE Delay search and~\eqref{eq:G}; rank-one reduction to $\mathbf{y}_{\mathrm{x},m}$, $\mathbf{y}_{\mathrm{y},m}$
\STATE $(\hat u_m,\hat\sigma^2_{u,m})=f_{\boldsymbol\Theta}(\mathbf{y}_{\mathrm{x},m})$, $(\hat v_m,\hat\sigma^2_{v,m})=f_{\boldsymbol\Theta}(\mathbf{y}_{\mathrm{y},m})$
\STATE Fixed precision $\boldsymbol\Lambda_m=\diag(\hat\sigma^{-2}_{u,m},\hat\sigma^{-2}_{v,m})$
\ENDFOR
\STATE $\mathbf{p}$: precision-weighted mean of the ray--sphere intersections
\FOR{round $r=0,1,2,3$}
\STATE $w_m\leftarrow1$ if $r=0$, else $\min\{1,(\nu+2)/(\nu+\|\mathbf{e}_m\|^2_{\boldsymbol\Lambda_m})\}$
\STATE Two Gauss--Newton steps~\eqref{eq:gn} with weights $w_m\boldsymbol\Lambda_m$
\ENDFOR
\ENSURE $\hat{\mathbf{p}}$, $\widehat{\boldsymbol\Sigma}_\mathbf{p}=\mathbf{U}_{\hat{\mathbf{p}}}\big(\sum_m w_m\mathbf{A}_m^{\mathrm{T}}\boldsymbol\Lambda_m\mathbf{A}_m\big)^{-1}\mathbf{U}_{\hat{\mathbf{p}}}^{\mathrm{T}}$, ellipse $(\mathbf{p}-\hat{\mathbf{p}})^{\mathrm{T}}\widehat{\boldsymbol\Sigma}_\mathbf{p}^{\dagger}(\mathbf{p}-\hat{\mathbf{p}})\le5.99$
\end{algorithmic}
\end{algorithm}
}

\begin{proposition}\label{prop:eff}
Assume independent, asymptotically centered Gaussian AOD errors, consistent precisions, nonsingular tangent information, and convergence to the correct local solution. If the NBE is efficient and calibrated, with $\boldsymbol\Lambda_m=\mathbf{J}_m$, then for $w_m=1$ the solution of~\eqref{eq:fusion} attains the constrained PEB~\eqref{eq:peb} asymptotically, and $\tr(\widehat{\boldsymbol\Sigma}_\mathbf{p})\to\mathrm{PEB}_\mathrm{con}^2$.
\end{proposition}
\begin{IEEEproof}
At $\mathbf{p}$, $\sum_m\mathbf{A}_m^{\mathrm{T}}\mathbf{J}_m\mathbf{A}_m=\mathbf{U}_\mathbf{p}^{\mathrm{T}}\mathbf{J}_\mathbf{p}\mathbf{U}_\mathbf{p}$.
For small errors, \eqref{eq:fusion} is a linear least-squares problem in tangent coordinates with weights that are the inverse error covariances.
The solution is the best linear unbiased estimate with covariance $(\mathbf{U}_\mathbf{p}^{\mathrm{T}}\mathbf{J}_\mathbf{p}\mathbf{U}_\mathbf{p})^{-1}$. Its trace equals $\mathrm{PEB}_\mathrm{con}^2$ in~\eqref{eq:peb}~\cite{marzetta1993simple}.
\end{IEEEproof}

\emph{Computational complexity:} The shared NBE has $33{,}945$ parameters and requires about $10^6$ multiply--accumulate operations per satellite, excluding delay search and decompositions. Fusion costs $\mathcal{O}(IM)$ for $M$ satellites and $I$ iterations, each requiring a $2\times2$ linear solve. Grid search over~\eqref{eq:F} with $16$ points per beam requires about $1.9\times10^4$ multiply--accumulates. The common delay search dominates both costs.

\section{Simulation Results}\label{sec:results}\label{section_4}
\looseness=-1 Unless otherwise stated, we use $f_\mathrm{c}=2$~GHz, $N_\mathrm{sc}=512$, $f_\mathrm{s}=15$~kHz, $H=200$~km, $24\times24$ satellite UPAs with $K_\mathrm{x}=K_\mathrm{y}=16$ DFT beams, and an $8\times8$ UT UPA with $4\times4$ beams. The UT is uniformly distributed over a spherical cap of radius $100$~km with random azimuth. The array normals point toward the cap center. Each trial starts from~\eqref{eq:H} with a delay drawn uniformly over the entire delay window. All results include delay estimation errors.
For $M=4$, the subsatellite points are $(-60,40)$, $(150,120)$, $(130,-150)$, and $(-170,-110)$~km (east, north) relative to the cap center, yielding elevation angles of $32^\circ$--$89^\circ$. For $M=2$, we use the first two satellites. Each result averages $1000$ trials.
We train the NBE on $6\times10^5$ mode vectors with $\bar\gamma\in[-50,25]$~dB using $4000$ Adam steps (batch size $1024$, one-cycle learning rate peaking at $2\times10^{-3}$).
We compare LUMEN with
\textit{(i)} ESPRIT+RCG, the two-step subspace method~\cite{li2026massive} combining tensor-ESPRIT, SNR-weighted least squares, and $35$ RCG iterations on the same $\mathbf{G}_m$,
\textit{(ii)} a black-box DNN with three layers and $512$ SiLU units that maps normalized mode vectors and peak SNRs from four satellites to the UT position. We train it using mean squared error on $3\times10^5$ samples of the reference snapshot with $\bar\gamma\in[-35,20]$~dB,
and \textit{(iii)} combinations of AOD estimators and weights in~\eqref{eq:fusion}. We evaluate ESPRIT, the CNN alone, the NBE, and Newton's method on~\eqref{eq:F} with three initialization strategies. These use the strongest beam, the two strongest beams (retaining the larger $F$), or a grid search with $16$ points per beam to obtain the ML estimate. We compare equal, SNR-based~\cite{li2026massive}, plug-in, learned, and oracle weights. Plug-in weights replace~\eqref{eq:unc} with $1/(-F''(\hat x))$, while oracle weights use the true EFIM $\mathbf{J}_m$.

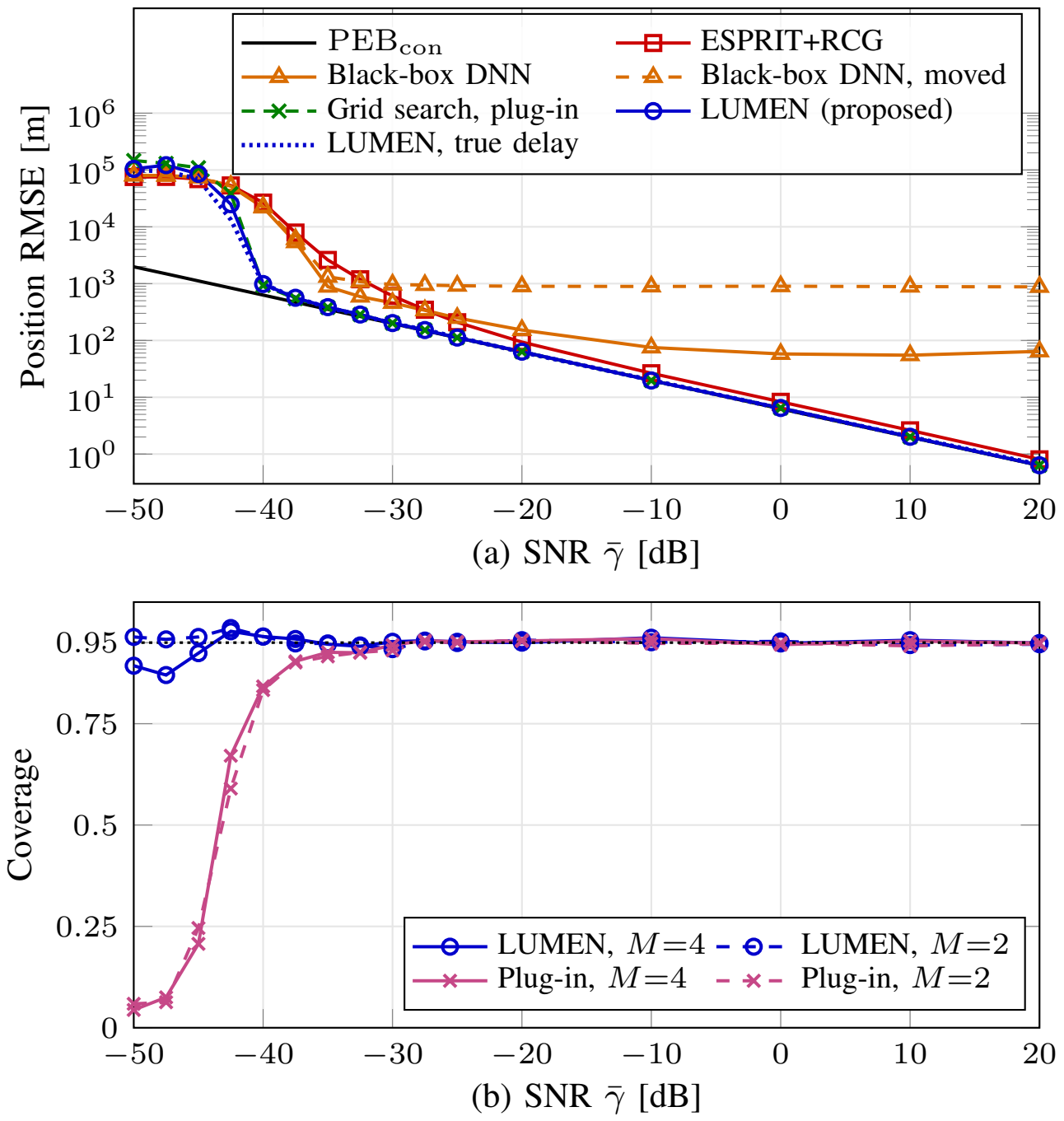
\begin{figure}[t]
\centering
\begin{tikzpicture}
\begin{groupplot}[
  group style={group size=1 by 2, vertical sep=0.95cm},
  width=\columnwidth,
  xmin=-50, xmax=20, xtick={-50,-40,-30,-20,-10,0,10,20},
  grid=major, grid style={gray!20},
  tick label style={font=\scriptsize}, label style={font=\footnotesize},
  xlabel style={yshift=3pt}, ylabel style={yshift=-3pt},
  every axis plot/.append style={line width=0.75pt, mark size=1.7pt},
]
\nextgroupplot[
  height=5.4cm, ymode=log, ylabel={Position RMSE [m]}, ymin=0.3, ymax=0.7e8,
  ytick={1,10,100,1000,10000,100000,1000000},
  xlabel={(a) SNR $\bar\gamma$ [dB]},
  legend style={font=\scriptsize, at={(0.545,0.99)}, anchor=north, cells={anchor=west},
                row sep=-2.5pt, inner sep=1.5pt, fill opacity=0.9, text opacity=1,
                /tikz/every even column/.append style={column sep=6pt}},
  legend columns=2,
]
\addlegendimage{black}\addlegendentry{$\mathrm{PEB}_\mathrm{con}$}
\addplot[black, forget plot] table[x=snr, y=peb, col sep=comma] {data/rmse_M4.csv};
\addlegendimage{red!80!black, mark=square}\addlegendentry{ESPRIT+RCG}
\addplot[red!80!black, mark=square, forget plot] table[x=snr, y=base, col sep=comma] {data/rmse_M4.csv};
\addlegendimage{orange!85!black, mark=triangle, mark size=2pt}\addlegendentry{Black-box DNN}
\addplot[orange!85!black, mark=triangle, mark size=2pt, forget plot] table[x=snr, y=bb, col sep=comma] {data/rmse_M4.csv};
\addlegendimage{orange!85!black, dashed, mark=triangle, mark size=2pt, mark options={solid}}\addlegendentry{Black-box DNN, moved}
\addplot[orange!85!black, dashed, mark=triangle, mark size=2pt, mark options={solid}, forget plot] table[x=snr, y=bb_moved, col sep=comma] {data/rmse_M4.csv};
\addlegendimage{darkgreen, densely dashed, mark=x, mark size=2.2pt, mark options={solid}}\addlegendentry{Grid search, plug-in}
\addplot[darkgreen, densely dashed, mark=x, mark size=2.2pt, mark options={solid}, forget plot] table[x=snr, y=grid_plug, col sep=comma] {data/rmse_M4.csv};
\addlegendimage{blue!80!black, mark=o}\addlegendentry{LUMEN (proposed)}
\addplot[blue!80!black, mark=o, forget plot] table[x=snr, y=lumen, col sep=comma] {data/rmse_M4.csv};
\addlegendimage{blue!80!black, densely dotted, line width=1pt}\addlegendentry{LUMEN, true delay}
\addplot[blue!80!black, densely dotted, line width=1pt, forget plot] table[x=snr, y=lumen_aligned, col sep=comma] {data/rmse_M4.csv};
\nextgroupplot[
  height=5.0cm, ylabel={Coverage}, ymin=0, ymax=1.05,
  ytick={0,0.25,0.5,0.75,0.95}, yticklabel style={/pgf/number format/fixed},
  xlabel={(b) SNR $\bar\gamma$ [dB]},
  legend style={font=\scriptsize, at={(0.985,0.04)}, anchor=south east, cells={anchor=west},
                row sep=-2.5pt, inner sep=1.5pt},
  legend columns=2,
]
\addlegendimage{blue!80!black, mark=o}\addlegendentry{LUMEN, $M{=}4$}
\addplot[blue!80!black, mark=o, forget plot] table[x=snr, y=cov_lumen, col sep=comma] {data/rmse_M4.csv};
\addlegendimage{blue!80!black, dashed, mark=o, mark options={solid}}\addlegendentry{LUMEN, $M{=}2$}
\addplot[blue!80!black, dashed, mark=o, mark options={solid}, forget plot] table[x=snr, y=cov_lumen, col sep=comma] {data/rmse_M2.csv};
\addlegendimage{magenta!80!black, mark=x, mark size=2pt}\addlegendentry{Plug-in, $M{=}4$}
\addplot[magenta!80!black, mark=x, mark size=2pt, forget plot] table[x=snr, y=cov_plug, col sep=comma] {data/rmse_M4.csv};
\addlegendimage{magenta!80!black, dashed, mark=x, mark size=2pt, mark options={solid}}\addlegendentry{Plug-in, $M{=}2$}
\addplot[magenta!80!black, dashed, mark=x, mark size=2pt, mark options={solid}, forget plot] table[x=snr, y=cov_plug, col sep=comma] {data/rmse_M2.csv};
\addplot[black, densely dotted, line width=0.6pt, forget plot] coordinates {(-50,0.95) (20,0.95)};
\end{groupplot}
\end{tikzpicture}
\caption{(a) Position RMSE and (b) coverage, i.e., how often the $95\%$ ellipse contains the UT, versus SNR for the full receive chain (dotted: LUMEN given the true delay). The dashed black-box curve uses the same network after the satellites have moved by $7.8$~km, i.e., one second of orbital motion.}
\label{fig:rmse}
\end{figure}

\looseness=-1 Fig.~\ref{fig:rmse}(a) shows that LUMEN closely follows $\mathrm{PEB}_\mathrm{con}$ over a wide SNR range. Both LUMEN and grid search achieve AOD accuracy close to the root CRB of Lemma~\ref{lem:decouple}, while beamspace ESPRIT remains less accurate even at high SNR. The advantage of LUMEN becomes more pronounced as the SNR decreases. Defining the operating range as the SNRs for which the RMSE remains below twice the PEB, LUMEN matches grid search and extends this range by 14~dB over ESPRIT+RCG. Although delay estimation becomes less reliable at low SNR, its impact on the operating range is negligible. The black-box DNN exhibits an error floor even at high SNR and loses accuracy after just one second of orbital motion. LUMEN adapts to changes in satellite geometry using only the updated satellite positions, without retraining.

\looseness=-1 TABLE~\ref{tab:ablation} shows where LUMEN gains its accuracy. With identical weighting, the NBE matches the accuracy of both the two-start Newton method and grid search, while ESPRIT performs poorly at low SNR. The Newton layers refine the coarse CNN estimates to achieve sub-beam accuracy. The main benefit of learning lies in estimating the reliability of each AOD. At low SNR, conventional weights underestimate the uncertainty of ambiguous AODs, giving them too much influence on the position estimate. Even the true EFIM fails to account for this ambiguity. Without Student-$t$ weighting, replacing the plug-in variance with the learned variance reduces the RMSE from 4.9~km to $980$~m at $-40$~dB. Student-$t$ weighting mainly protects against remaining outliers at a small cost in accuracy at high SNR.

\looseness=-1 A useful confidence ellipse should be both small and accurate. TABLE~\ref{tab:ablation} therefore reports the median semi-major axis $a_{95}$ alongside coverage. The plug-in ellipses remain close to the CRB ellipse defined by~\eqref{eq:peb}, but their coverage drops sharply at low SNR (Fig.~\ref{fig:rmse}(b)). Both variance estimates distinguish ambiguous AODs from reliable ones. The key difference is how much uncertainty they assign to ambiguous AODs. The learned variance captures their uncertainty more accurately, with 97\% of ambiguous AODs falling within their confidence intervals compared with only 0.1\% for the plug-in variance. This improvement comes at the cost of slightly larger ellipses for reliable estimates. Below the operating range, the LUMEN ellipses expand as the positioning error increases, warning the UT when its position estimate becomes unreliable.

\looseness=-1 TABLE~\ref{tab:general} evaluates how well the trained NBE generalizes to random satellite constellations without retraining. For each $M$, we test $1000$ constellations with subsatellite points uniformly distributed within $300$~km of the cap center and random array rolls. LUMEN remains close to the PEB across all constellation sizes at high SNR. Its advantage over ESPRIT+RCG grows at low SNR, with a 9--10-fold reduction in RMSE at $-35$~dB for $M\ge2$.

\looseness=-1 Finally, we introduce i.i.d.\ phase errors with a standard deviation of $5^\circ$ in each satellite UPA, unknown to the receiver. The errors are either redrawn in every trial or fixed per satellite ($10$ unseen patterns, $500$ trials each). All methods reach an error floor at high SNR (TABLE~\ref{tab:robust}). The plug-in weights ignore array imperfections, while the NBE trained on ideal arrays estimates their impact inconsistently across satellites. Retraining LUMEN with random phase errors improves its accuracy over grid search by 13\% at $0$~dB and restores near-nominal coverage. At low SNR, LUMEN remains reliable across all fixed patterns, while grid search fails for some patterns. At high SNR, however, fixed phase errors introduce a systematic bias. The learned variance captures this bias only on average, leading to variations in coverage across patterns.

\section{Conclusion}
\looseness=-1 LUMEN locates a UT using AODs from multiple massive MIMO LEO satellites without clock synchronization. A network trained on individual satellite observations estimates the AODs and their uncertainties. Gauss--Newton fusion on the Earth's surface then provides a position estimate and its confidence ellipse. The NBE matches the accuracy of likelihood grid search, while the learned variances reduce the influence of ambiguous AODs at low SNR and maintain well-calibrated confidence ellipses. Future work will address multipath, orbital uncertainties, array and orientation errors, and more efficient delay estimation.

\begin{table}[t]
{\centering
\caption{Position RMSE [m], coverage of the $95\%$ ellipse, and its median semi-major axis $a_{95}$ [m] ($M=4$)}
\label{tab:ablation}
\setlength{\tabcolsep}{7.7pt}
\footnotesize
{\begin{tabular}{@{}lccccc@{}}
\toprule
 & \multicolumn{3}{c}{RMSE} & \multicolumn{2}{c}{$-40$~dB}\\
\cmidrule(lr){2-4}\cmidrule(l){5-6}
$\bar\gamma$ [dB] & $0$ & $-35$ & $-40$ & Cov. & $a_{95}$\\
\midrule
$\mathrm{PEB}_\mathrm{con}$ / CRB ellipse & 6.25 & 353 & 629 & -- & 1.1\,k \\ \midrule
\multicolumn{6}{@{}l}{\emph{AOD estimator; plug-in weights, Student-$t$}} \\
\quad ESPRIT & 8.34 & 1.9\,k & 42\,k & 9\% & 2.5\,k \\
\quad Strongest beam + Newton & 6.48 & 381 & 995 & 84\% & 1.2\,k \\
\quad Two-start Newton & 6.48 & 381 & 932 & 84\% & 1.2\,k \\
\quad Grid search of~\eqref{eq:F} & 6.48 & 381 & 930 & 84\% & 1.2\,k \\
\quad CNN only & 61.4 & 435 & 1.0\,k & 79\% & 1.3\,k \\
\quad NBE & 6.48 & 381 & 929 & 84\% & 1.2\,k \\
\multicolumn{6}{@{}l}{\emph{Weights; NBE AODs, Student-$t$}} \\
\quad Equal & 6.58 & 397 & 24\,k & -- & -- \\
\quad SNR & 6.36 & 375 & 18\,k & -- & -- \\
\quad Oracle EFIM & 6.48 & 381 & 5.3\,k & 82\% & 1.2\,k \\
\quad Learned, w/o Student-$t$ & 6.36 & 382 & 980 & 96\% & 2.0\,k \\
\textbf{Learned (LUMEN)} & \textbf{6.48} & \textbf{385} & \textbf{983} & \textbf{97\%} & \textbf{2.0\,k} \\
\multicolumn{6}{@{}l}{\emph{Other methods}} \\
\quad ESPRIT+RCG & 8.32 & 2.6\,k & 27\,k & -- & -- \\
\bottomrule
\end{tabular}
}
\par}
\vspace{0mm}
{\centering
\caption{Generalization to random constellations without retraining: RMSE [m] and coverage of LUMEN}
\label{tab:general}
\setlength{\tabcolsep}{2.2pt}
\footnotesize
{\setlength{\tabcolsep}{1.8pt}%
\begin{tabular}{@{}c|cccc|cccc@{}}
\toprule
 & \multicolumn{4}{c|}{$\bar\gamma=0$~dB} & \multicolumn{4}{c}{$\bar\gamma=-35$~dB}\\
$M$ & PEB & ESPRIT+RCG & LUMEN & Cov. & PEB & ESPRIT+RCG & LUMEN & Cov.\\
\midrule
1 & 24.7 & 30.7 & \textbf{24.0} & 96\% & 1.4\,k & 15\,k & \textbf{30\,k} & 95\% \\
2 & 13.2 & 18.1 & \textbf{13.5} & 94\% & 744 & 7.8\,k & \textbf{858} & 94\% \\
3 & 9.70 & 12.9 & \textbf{9.80} & 96\% & 550 & 5.7\,k & \textbf{651} & 95\% \\
4 & 8.15 & 10.7 & \textbf{8.16} & 96\% & 449 & 4.4\,k & \textbf{515} & 94\% \\
5 & 6.96 & 9.21 & \textbf{7.06} & 95\% & 395 & 4.4\,k & \textbf{445} & 95\% \\
6 & 6.24 & 8.42 & \textbf{6.41} & 95\% & 352 & 4.2\,k & \textbf{417} & 93\% \\
\bottomrule
\end{tabular}
}
\par}
\vspace{1mm}
{\centering
\caption{RMSE [m] and coverage of the $95\%$ ellipse with $5^\circ$ element phase errors, redrawn in every trial or fixed per satellite}
\label{tab:robust}
\setlength{\tabcolsep}{3.46pt}
\footnotesize
{\begin{tabular}{@{}lcccccccc@{}}
\toprule
 & \multicolumn{4}{c}{Redrawn in every trial} & \multicolumn{4}{c}{Fixed per satellite}\\
\cmidrule(lr){2-5}\cmidrule(l){6-9}
 & \multicolumn{2}{c}{RMSE [m]} & \multicolumn{2}{c}{Cov.} & \multicolumn{2}{c}{RMSE [m]} & \multicolumn{2}{c}{Cov.}\\
$\bar\gamma$ [dB] & $0$ & $-40$ & $0$ & $-40$ & $0$ & $-40$ & $0$ & $-40$\\
\midrule
ESPRIT+RCG & 46.4 & 27\,k & -- & -- & 45.0 & 27\,k & -- & -- \\
Strongest beam, plug-in & 44.0 & 1.5\,k & 16\% & 85\% & 51.3 & 967 & 9\% & 82\% \\
Grid search, plug-in & 44.0 & 991 & 16\% & 85\% & 51.3 & 965 & 9\% & 83\% \\
LUMEN, ideal & 56.6 & 979 & 64\% & 96\% & 53.5 & 994 & 69\% & 95\% \\
\textbf{LUMEN, retrained} & 38.5 & 982 & 93\% & 95\% & 39.0 & 1.0\,k & 99\% & 95\% \\
\bottomrule
\end{tabular}
}
\par}
\end{table}

\section*{Acknowledgment}
OpenAI Codex (\texttt{GPT-6 Astra}) assisted with proofreading,
reference verification, related-work review (\S\ref{section_1}),
technical refinement (\S\ref{section_2}--\S\ref{section_4}),
and simulation code (\S\ref{section_4}).
The authors retain full responsibility for the content and results.

\bibliographystyle{IEEEtran}
\bibliography{refs}

\begin{thebibliography}{10}
\providecommand{\url}[1]{#1}
\csname url@samestyle\endcsname
\providecommand{\newblock}{\relax}
\providecommand{\bibinfo}[2]{#2}
\providecommand{\BIBentrySTDinterwordspacing}{\spaceskip=0pt\relax}
\providecommand{\BIBentryALTinterwordstretchfactor}{4}
\providecommand{\BIBentryALTinterwordspacing}{\spaceskip=\fontdimen2\font plus
\BIBentryALTinterwordstretchfactor\fontdimen3\font minus
  \fontdimen4\font\relax}
\providecommand{\BIBforeignlanguage}[2]{{%
\expandafter\ifx\csname l@#1\endcsname\relax
\typeout{** WARNING: IEEEtran.bst: No hyphenation pattern has been}%
\typeout{** loaded for the language `#1'. Using the pattern for}%
\typeout{** the default language instead.}%
\else
\language=\csname l@#1\endcsname
\fi
#2}}
\providecommand{\BIBdecl}{\relax}
\BIBdecl

\bibitem{reid2018broadband}
T.~G.~R. Reid \emph{et~al.}, ``Broadband {LEO} constellations for navigation,''
  \emph{NAVIGATION, J. Inst. Navig.}, vol.~65, no.~2, pp. 205--220, 2018.

\bibitem{3gpp38811}
{3GPP}, ``Study on {New Radio} ({NR}) to support non-terrestrial networks,''
  3rd Generation Partnership Project, Tech. Rep. TR 38.811, v15.4.0, Sep. 2020.

\bibitem{xiang2024massive}
Z.~Xiang \emph{et~al.}, ``Massive {MIMO} downlink transmission for multiple
  {LEO} satellite communication,'' \emph{IEEE Trans. Commun.}, vol.~72, no.~6,
  pp. 3352--3364, Jun. 2024.

\bibitem{you2024integrated}
L.~You \emph{et~al.}, ``Integrated communications and localization for massive
  {MIMO} {LEO} satellite systems,'' \emph{IEEE Trans. Wirel. Commun.}, vol.~23,
  no.~9, pp. 11\,061--11\,075, Sep. 2024.

\bibitem{zhu2025robust}
Y.~Zhu \emph{et~al.}, ``Robust precoding for massive {MIMO} {LEO} satellite
  localization systems,'' \emph{IEEE Trans. Veh. Technol.}, vol.~74, no.~2, pp.
  3434--3438, Feb. 2025.

\bibitem{emenonye2025fundamentals}
D.-R. Emenonye \emph{et~al.}, ``Fundamentals of {LEO}-based localization,''
  \emph{IEEE Trans. Inf. Theory}, vol.~71, no.~7, pp. 5277--5311, Jul. 2025.

\bibitem{li2026massive}
H.~Li \emph{et~al.}, ``Massive {MIMO} for multi-{LEO} satellite positioning,''
  \emph{IEEE Wirel. Commun. Lett.}, vol.~15, pp. 785--789, 2026.

\bibitem{zoltowski1996closed}
M.~D. Zoltowski, M.~Haardt, and C.~P. Mathews, ``Closed-form {2-D} angle
  estimation with rectangular arrays in element space or beamspace via unitary
  {ESPRIT},'' \emph{IEEE Trans. Signal Process.}, vol.~44, no.~2, pp. 316--328,
  Feb. 1996.

\bibitem{zhu2018gnss}
N.~Zhu \emph{et~al.}, ``{GNSS} position integrity in urban environments: A
  review of literature,'' \emph{IEEE Trans. Intell. Transp. Syst.}, vol.~19,
  no.~9, pp. 2762--2778, Sep. 2018.

\bibitem{vieira2017deep}
J.~Vieira \emph{et~al.}, ``Deep convolutional neural networks for massive
  {MIMO} fingerprint-based positioning,'' in \emph{Proc. IEEE PIMRC}, Montreal,
  QC, Canada, Oct. 2017, pp. 1--6.

\bibitem{papageorgiou2021deep}
G.~K. Papageorgiou, M.~Sellathurai, and Y.~C. Eldar, ``Deep networks for
  direction-of-arrival estimation in low {SNR},'' \emph{IEEE Trans. Signal
  Process.}, vol.~69, pp. 3714--3729, 2021.

\bibitem{shmuel2024subspacenet}
D.~H. Shmuel \emph{et~al.}, ``{SubspaceNet}: Deep learning-aided subspace
  methods for {DoA} estimation,'' \emph{IEEE Trans. Veh. Technol.}, vol.~74,
  no.~3, pp. 4962--4976, 2025.

\bibitem{jalali2026feeding}
J.~Jalali \emph{et~al.}, ``Feeding back only what the orbit cannot predict:
  Ephemeris-aided learned {CSI} feedback for {LEO} satellite downlinks,''
  \href{https://arxiv.org/abs/2612.14136}{arXiv:2612.14136}, Dec. 2026.

\bibitem{shlezinger2023model}
N.~Shlezinger \emph{et~al.}, ``Model-based deep learning,'' \emph{Proc. IEEE},
  vol. 111, no.~5, pp. 465--499, May 2023.

\bibitem{monga2021algorithm}
V.~Monga, Y.~Li, and Y.~C. Eldar, ``Algorithm unrolling: Interpretable,
  efficient deep learning for signal and image processing,'' \emph{IEEE Signal
  Process. Mag.}, vol.~38, no.~2, pp. 18--44, Mar. 2021.

\bibitem{kendall2017uncertainties}
A.~Kendall and Y.~Gal, ``What uncertainties do we need in {Bayesian} deep
  learning for computer vision?'' in \emph{Proc. NeurIPS}, Long Beach, CA, USA,
  Dec. 2017, pp. 5574--5584.

\bibitem{marzetta1993simple}
T.~L. Marzetta, ``A simple derivation of the constrained multiple parameter
  {Cram\'er--Rao} bound,'' \emph{IEEE Trans. Signal Process.}, vol.~41, no.~6,
  pp. 2247--2249, Jun. 1993.

\bibitem{nix1994estimating}
D.~A. Nix and A.~S. Weigend, ``Estimating the mean and variance of the target
  probability distribution,'' in \emph{Proc. IEEE Int. Conf. Neural Netw.
  (ICNN)}, Orlando, FL, USA, Jun. 1994, pp. 55--60.

\end{thebibliography}

\end{document}